\pdfoutput=1
\newif\ifieee
\IfFileExists{IEEEtran.cls}{\ieeetrue}{\ieeefalse}
\ifieee
  \documentclass[conference]{IEEEtran}
  \IEEEoverridecommandlockouts
\else
  \documentclass[10pt,twocolumn,letterpaper]{article}
  \usepackage[margin=0.75in,top=0.75in,bottom=1in,columnsep=0.2in]{geometry}
  \usepackage{titlesec}

  \titleformat{\section}{\centering\normalsize\scshape}{\Roman{section}.}{0.5em}{}
  \titleformat{\subsection}{\itshape}{\Alph{subsection}.}{0.5em}{}
  \titlespacing{\section}{0pt}{1.2ex}{0.8ex}
  \titlespacing{\subsection}{0pt}{1ex}{0.5ex}
  \newenvironment{IEEEkeywords}{\par\noindent\textit{Index Terms:} }{\par}
  \providecommand{\IEEEauthorblockN}[1]{#1}
  
\fi
\usepackage[T1]{fontenc}
\usepackage[utf8]{inputenc}
\usepackage{amsmath,amssymb,amsthm,bm}
\usepackage{algorithm}
\usepackage{algorithmic}
\usepackage{xcolor}
\usepackage[expansion=false]{microtype}
\usepackage[colorlinks=true,linkcolor=blue!60!black,citecolor=blue!60!black,urlcolor=blue!60!black]{hyperref}

\theoremstyle{plain}
\newtheorem{proposition}{Proposition}
\theoremstyle{remark}

\newcommand{\R}{\mathbb{R}}
\newcommand{\E}{\mathbb{E}}
\newcommand{\PP}{\mathbb{P}}
\newcommand{\dd}{\,\mathrm{d}}
\newcommand{\cA}{\mathcal{A}}
\newcommand{\cAt}{\widetilde{\mathcal{A}}}
\newcommand{\cL}{\mathcal{L}}
\newcommand{\cE}{\mathcal{E}}
\newcommand{\cD}{\mathcal{D}}
\newcommand{\cH}{\mathcal{H}}
\newcommand{\cQ}{\mathcal{Q}}
\newcommand{\cN}{\mathcal{N}}
\newcommand{\cP}{\mathcal{P}}
\newcommand{\cJ}{\mathcal{J}}
\newcommand{\vy}{\bm{y}}
\newcommand{\vu}{\bm{u}}
\newcommand{\vY}{\bm{Y}}
\newcommand{\vYt}{\widetilde{\bm{Y}}}
\newcommand{\valpha}{\bm{\alpha}}
\newcommand{\valphat}{\widetilde{\bm{\alpha}}}
\newcommand{\ve}{\bm{e}}
\newcommand{\vW}{\bm{W}}
\newcommand{\vWt}{\widetilde{\bm{W}}}
\newcommand{\vf}{\bm{f}}
\newcommand{\vg}{\bm{g}}
\newcommand{\vb}{\widetilde{\bm{b}}}
\newcommand{\mSig}{\bm{\Sigma}}
\newcommand{\vobs}{\bm{z}}
\newcommand{\lme}{\operatorname{logmeanexp}}
\DeclareMathOperator{\diag}{diag}
\DeclareMathOperator{\tr}{tr}

\title{Deep Splitting for the Filtering Equations of Regime-Switching Diffusions, with an Application to Power System State Estimation under Hidden Line Outages}

\ifieee
\author{\IEEEauthorblockN{Tadashi Kikuchi}}
\else
\author{Tadashi Kikuchi}
\date{}
\fi

\begin{document}
\maketitle

\begin{abstract}
Filtering a diffusion that is modulated by a hidden finite-state Markov chain and observed discretely in noise requires, between observations, the solution of a system of coupled Fokker--Planck equations, one per regime. The system has no closed form once the drift is nonlinear or the switching intensities depend on the state. This paper extends the deep splitting method to that system. The system is rewritten as a single Feynman--Kac expectation over a dual hybrid process whose chain has the transposed intensities, and the expectation is learned one time step at a time by a network with one log-density head per regime. The observation update requires no training, and the regime probabilities are obtained by importance sampling. Both phases of the recursion are shown to be non-expansive in the relative error of the densities, and the conservation of mass yields an error indicator that requires no reference solution. The scheme is specified for the state estimation of a power system whose topology is a hidden chain over line-outage states, with the stochastic structure-preserving swing dynamics and the line-failure rates of a kinetic Monte Carlo cascade model, and with phasor measurements.
\end{abstract}


\section{Introduction}\label{sec:intro}

A diffusion whose coefficients are modulated by a finite-state Markov chain is the hybrid switching diffusion of \cite{yin2010}. When the coefficients are linear, it is the Markov jump linear system of control \cite{costa2013}. When such a process is observed at discrete times in noise, its filtering law has no finite set of sufficient statistics \cite{bauerle2015}. In the affine class, where the drift and the squared diffusion coefficient are affine in the state and the intensities are constant, the first two moments of every regime propagate exactly between observations, and the collapsed Gaussian recursions of \cite{blom1988, kim1994} are adequate filters. Outside that class the prediction phase is a system of coupled Fokker--Planck equations without closed form. In more than a few dimensions neither grids nor moment recursions apply.

The dynamic state estimation of a power system from phasor measurement units \cite{zhao2019} under an uncertain network topology is a problem of this kind. The rotor states of the machines follow the swing equations \cite{kundur1994} in stochastic form \cite{milano2013, roth2021}. The topology enters through the susceptances, and an unreported line outage changes the dynamics while the estimator assumes the old network \cite{tate2008, yang2021}. The injections are sines of the angle differences, and the rate at which a line fails is set by the energy barrier of its loading \cite{roth2021}. The model is therefore outside the affine class, its outage regimes are rare, and its dimension is about twice the number of buses.

Deep splitting \cite{beck2021} solves parabolic equations in high dimension by a splitting in time. Each step regresses a network on a Feynman--Kac target built from the previous network and simulated paths, so that no derivative of the solution is required. The method has been applied to the Zakai equation \cite{beck2020, baagmark2023, crisan2022}. A convergence analysis of the prediction--update recursion based on the Fokker--Planck equation is given in \cite{baagmark2026}, and a deep density approximation for high-dimensional filtering in \cite{baagmark2025}. The method has not been applied to a hybrid state, in which the chain couples the regimes through a zeroth-order term that depends on the state whenever the intensities do. It is also the density-level counterpart of the Kalman--Bucy informed network \cite{nagel2022} and of its switching extension \cite{kikuchi2026}, which are trained on the residuals of the moment equations and are therefore confined to the affine class.

I make three contributions: (i) a Feynman--Kac representation of the switching prediction phase over a dual hybrid process whose chain has the transposed, state-dependent intensities; (ii) a deep splitting scheme with one log-density head per regime, an observation step without training, and importance-sampled regime masses; (iii) a non-expansiveness result under which the global error is the sum of the one-step errors, together with a mass-conservation diagnostic. Section~\ref{sec:problem} formulates the problem and Section~\ref{sec:power} the power system model. Section~\ref{sec:method} presents the method. Section~\ref{sec:discussion} discusses limitations, extensions and the numerical evaluation in progress, and Section~\ref{sec:conclusion} concludes.

\section{Problem Formulation}\label{sec:problem}

Scalars are italic, and vectors (columns) and matrices are bold. $\bm{I}_d$ is the identity, $\partial_a$ the partial derivative with respect to the $a$-th coordinate of $\vy$, and $\|\cdot\|_\infty$ the supremum norm.

\subsection{Hybrid Diffusion and Observations}

On a filtered probability space let $\vW$ be a $d$-dimensional Brownian motion and $\valpha$ a continuous-time chain with values in the canonical basis $\cE=\{\ve_1,\dots,\ve_n\}$ of $\R^{n}$. The factor $\vY$ takes values in an open set $\cD\subseteq\R^{d}$, and the hybrid state $(\vY,\valpha)$ follows
\begin{equation}\label{eq:sde}
\dd\vY_t=\vf(\vY_t,\valpha_t)\dd t+\vg(\vY_t,\valpha_t)\dd\vW_t,
\end{equation}
while the chain jumps from $\ve_j$ to $\ve_k$, $j\ne k$, at the state-dependent intensity $q_{jk}(\vY_t)$. The intensities $q_{jk}:\cD\to\R_{\ge0}$ are bounded and continuous, and $q_{jj}:=-\sum_{k\ne j}q_{jk}$. Write $\mSig=\vg\vg^{\mathsf T}$. State-dependent intensities are the defining feature of the hybrid switching diffusions of \cite{yin2010}: the chain is Markov only jointly with the factor. The pair is observed at $t_i=i\Delta$, $i=1,\dots,N$, through $\vobs_i$, with the regime-conditional density $\ell_k(\vobs_i\mid\vy)$ of $\vobs_i$ given $(\vY_{t_i},\valpha_{t_i})=(\vy,\ve_k)$. The observations are conditionally independent across dates given the hybrid path. The Fokker--Planck operator of regime $k$ is
\begin{equation}\label{eq:fp}
\cA_k^{*}\rho=-\sum_a\partial_a\bigl(f_a(\cdot,\ve_k)\rho\bigr)+\tfrac12\sum_{a,b}\partial_{ab}\bigl(\Sigma_{ab}(\cdot,\ve_k)\rho\bigr).
\end{equation}

\subsection{Filtering Equations}\label{sec:filter}

Let $\rho_t(\vy,\ve_k)$, $t\in[t_{i-1},t_i)$, be the unnormalized filtering law, $\rho_t(\vy,\ve_k)\dd\vy\propto\PP(\vY_t\in\dd\vy,\valpha_t=\ve_k\mid\vobs_{1:i-1})$. It evolves in two phases \cite{bain2009}. Between observations it follows the forward equation of $(\vY,\valpha)$,
\begin{equation}\label{eq:pred}
\partial_t\rho_t(\cdot,\ve_k)=\cA_k^{*}\rho_t(\cdot,\ve_k)+\sum_{j=1}^{n}q_{jk}(\cdot)\,\rho_t(\cdot,\ve_j),
\end{equation}
for $k=1,\dots,n$, which transports mass within each regime by $\cA_k^{*}$ and between regimes at the intensities $q_{jk}(\vy)$, pointwise in $\vy$. At each observation it is multiplied by the likelihood,
\begin{equation}\label{eq:update}
\rho_{t_i}(\vy,\ve_k)=\ell_k(\vobs_i\mid\vy)\,\rho_{t_i^{-}}(\vy,\ve_k).
\end{equation}
With the regime masses $m_k(t):=\int_{\cD}\rho_t(\vy,\ve_k)\dd\vy$, the regime probabilities are $\pi_k(t)=m_k(t)/\sum_j m_j(t)$, the normalized law is $\rho_t/\sum_k m_k(t)$, and the one-step predictive likelihood is
\begin{equation}\label{eq:Z}
Z_i=\frac{\sum_k\int_{\cD}\ell_k(\vobs_i\mid\vy)\,\rho_{t_i^{-}}(\vy,\ve_k)\dd\vy}{\sum_k m_k(t_i^{-})},
\end{equation}
so that $\sum_i\log Z_i$ is the log-likelihood of the parameters. The update \eqref{eq:update} is a pointwise multiplication. The prediction \eqref{eq:pred} closes at second order only when $\vf$ and $\mSig$ are affine in $\vy$ and the intensities are constant: the time derivatives of the first two moments of each regime are then linear in those moments and in the regime masses \cite[Prop.~1]{kikuchi2026}. A nonlinear drift or a state-dependent intensity produces moments of $q_{jk}(\vy)\rho_t(\vy,\ve_j)$ that are not functions of the moments of $\rho_t$. Every source of intractability is therefore in \eqref{eq:pred}.

\section{Power System Model with Hidden Line Outages}\label{sec:power}

The model is the stochastic grid model of Roth et al.\ \cite{roth2021}. It writes the structure-preserving swing equations of Bergen and Hill \cite{bergen1981} as a port-Hamiltonian system with fluctuation--dissipation noise and derives from it the rate at which a line fails. The chain and its intensities are those of the kinetic Monte Carlo cascade model of the same paper. The observation model is the only element added here. In this section $a$ and $b$ denote buses. The grid has $N_b=1+n_g+n_\ell$ buses: a slack bus, $n_g$ generator buses and $n_\ell$ load buses. The factor is $\vy=(\bm{\omega},\bm{\theta},\bm{V}_\ell)\in\R^{d}$ with $d=2N_b-1$: the frequencies of the slack and generator buses, the angles of the generator and load buses relative to the slack, and the voltage magnitudes of the load buses. The generator voltages are fixed. The energy is
\begin{equation}\label{eq:energy}
\cH(\vy)=\tfrac12\bm{\omega}^{\mathsf T}\bm{M}_g\bm{\omega}+\tfrac12\sum_{(a,b)}B_{ab}|v_a-v_b|^{2}-\bm{P}^{0}\!\cdot\bm{\theta}-\bm{Q}^{0}_\ell\!\cdot\log\bm{V}_\ell,
\end{equation}
where $v_a=V_ae^{\mathrm j\theta_a}$, $B_{ab}$ are the susceptances of the lossless network, $\bm{M}_g$ is the diagonal matrix of the generator inertias, and $\bm{P}^{0}$, $\bm{Q}^{0}_\ell$ are the scheduled injections. The dynamics of topology $k$ are
\begin{equation}\label{eq:sph}
\dd\vy_t=(\bm{J}-\bm{S})\nabla\cH^{(k)}(\vy_t)\dd t+\sqrt{2\tau}\,\bm{S}^{1/2}\dd\bm{W}_t,
\end{equation}
where $\bm{J}$ is the constant skew-symmetric matrix that pairs the frequencies with the angles and
\begin{equation}\label{eq:S}
\bm{S}=\diag\bigl(\bm{M}_g^{-1}\bm{D}_g\bm{M}_g^{-1},\;\bm{\Pi}_2\bm{D}_d^{-1}\bm{\Pi}_2^{\mathsf T},\;\varepsilon^{-1}\bm{I}_{n_\ell}\bigr)
\end{equation}
is the dissipation of generator damping, frequency-dependent loads and load-voltage relaxation, where $\bm{\Pi}_2\in\{0,1\}^{(N_b-1)\times n_\ell}$ places the load angles among the angles. Written out, the generator frequencies obey the swing equations $\bm{M}_g\dd\bm{\omega}=-(\bm{D}_g\bm{\omega}+\bm{\Pi}_1(\bm{p}(\vy)-\bm{P}^{0}))\dd t+\sqrt{2\tau\bm{D}_g}\,\dd\bm{W}$, where $\bm{p}(\vy)$ is the vector of active injections of the network and $\bm{\Pi}_1\in\{0,1\}^{(n_g+1)\times N_b}$ selects the slack and generator buses. The generator angles follow their frequencies. The load angles relax at the rate $\bm{D}_d^{-1}$ of the active mismatch and the load voltages at the rate $\varepsilon^{-1}$ of the reactive mismatch, each with its own noise. The scalar $\tau$ sets the intensity of the load and generation fluctuations. The noise enters through the dissipative blocks only, so the diffusion matrix $2\tau\bm{S}$ is constant and singular on the generator angles. The stationary law of a fixed topology is proportional to $e^{-\cH/\tau}$. Topology $k$ has the susceptances of the intact network with line $l_k$ removed, $\cH^{(k)}$ is its energy and $\bar\vy_k$ its stable equilibrium. The regime acts on the drift alone.

A line $l=(a,b)$ fails when its line energy $\Theta_l(\vy)=B_{ab}^{2}|v_a-v_b|^{2}$, the squared magnitude of the line current, reaches the threshold $\Theta_l^{\max}$, the square of $1.2$ times the current rating. In the small-noise limit this first exit occurs at the Arrhenius rate
\begin{equation}\label{eq:rate}
\lambda_l=C_l\,\tau^{-1/2}e^{-\Delta\cH_l/\tau},\qquad\Delta\cH_l=\cH(\vy^{*}_l)-\cH(\bar\vy),
\end{equation}
where $\vy^{*}_l$ minimizes $\cH$ on $\{\Theta_l=\Theta_l^{\max}\}$ and $C_l$ is the prefactor of \cite[Sec.~2]{roth2021}, built from $\nabla\cH$ and the Hessians at $\bar\vy$ and $\vy^{*}_l$. The kinetic Monte Carlo model of \cite{roth2021} replaces the exits by a chain over topologies with these rates. The hidden chain of the present model is the first step of that chain within an observation window. Regime $\ve_1$ is the intact network, regime $\ve_k$, $k=2,\dots,n$, is the network with line $l_k$ removed, $q_{1k}=\lambda_{l_k}$, and $q_{jk}=0$ otherwise. The monitored lines $l_2,\dots,l_n$ are the lines whose rate is at least $10^{-4}$ times the largest rate and whose removal does not split the network. The other lines do not fire on the scale of a window. The intensities are constant in the state and encode the loading of each line through its barrier. State-dependent intensities, such as the loading dependence of the hidden-failure model of \cite{chen2005}, enter the scheme of Section~\ref{sec:method} pointwise, but they are not part of the model. The observations are phasor measurements at the slack and generator buses at the rate $1/\Delta$, read as frequencies and relative angles, which are coordinates of $\vy$:
\begin{equation}\label{eq:obs_inst}
\ell_k(\vobs_i\mid\vy)=\mathcal{N}\bigl(\vobs_i;\bm{H}\vy,\bm{R}\bigr),\;\;\bm{R}=\diag(\sigma_\omega^{2}\bm{I}_{n_g+1},\sigma_\theta^{2}\bm{I}_{n_g}),
\end{equation}
where $\bm{H}\in\{0,1\}^{(2n_g+1)\times d}$ selects the measured coordinates, and a partial deployment selects a subset of them. The density is the same in every regime. The topology is not measured, and all information about it reaches the filter through the prediction phase. Linearizing $\nabla\cH^{(k)}$ about $\bar\vy_k$ turns \eqref{eq:sph} into a Markov jump linear system \cite{costa2013}, a member of the affine class, whose exact moment recursion \cite[Prop.~1]{kikuchi2026} provides a closed-form benchmark in that limit. The full model has the sine and cosine of the angle differences and the logarithm of the voltages in its drift, and its moments do not close.

The geometry of the regime densities determines the numerics. Under the intact regime the law is a single mode of width $w$ set by the measurement noise. The density of an outage regime that has not occurred is the mass that entered it since the last observation. This mass is swept away from the mode at the speed $|\bm{a}_k-\bm{a}_1|$, the difference between the drifts of the two topologies at the mode, which equals the change in the network injections divided by the inertias. The width $w$ is of the order of the phasor noise. The result is an inflow sheet: a thin filament whose length grows with the time since the last observation and whose mass relative to the mode is $\lambda h$ over a prediction step of length $h$. At the rates \eqref{eq:rate} of a securely operated grid, $\lambda h$ is of the order of $10^{-6}$ to $10^{-3}$. A particle representation needs far more than $1/(\lambda h)$ particles to place any mass on the sheet, whereas a representation of the logarithm of the density describes the sheet with the same parameters that describe the mode. The shape of the sheet, rather than its mass, holds the information on whether an outage has occurred since the last observation. A scheme that represents the densities on a common support, or that resolves the jump time only to $h$, therefore cannot detect a switch within an observation interval. The scheme of the next section is built around this sheet.

\section{Deep Splitting for the Switching Filter}\label{sec:method}

Each observation interval is divided into $M$ inner steps of length $h=\Delta/M$, $t_{i-1}=s_0<\dots<s_M=t_i$. On each inner step the prediction \eqref{eq:pred} is advanced by one deep splitting step, from a network that represents $\rho_{s_\nu}$ to one that represents $\rho_{s_{\nu+1}}$. At $s_M$ the update \eqref{eq:update} is applied. This is the splitting-up of \cite{gyongy2003, crisan2022} in time only, and the two phases of Section~\ref{sec:filter} remain separate. The error of Section~\ref{sec:theory} accumulates additively over the regressions, whereas the time discretization of the dual process is controlled by its substeps. The default is therefore $M=1$, and $M>1$ is reserved for observation intervals over which the dual paths of Section~\ref{sec:dual} grow too far.

\subsection{Dual Hybrid Process}\label{sec:dual}

Expanding the derivatives in \eqref{eq:fp} by the product rule gives $\cA_k^{*}\rho=\tfrac12\sum_{a,b}\Sigma_{ab}\partial_{ab}\rho+\sum_a\widetilde b_a\partial_a\rho+c\rho$ with
\begin{equation}\label{eq:dualcoef}
\widetilde b_a=\sum_b\partial_b\Sigma_{ab}-f_a,\qquad c=\tfrac12\sum_{a,b}\partial_{ab}\Sigma_{ab}-\sum_a\partial_af_a,
\end{equation}
all evaluated at $(\cdot,\ve_k)$. The chain term splits as
\begin{equation}\label{eq:chainsplit}
\sum_jq_{jk}\rho(\cdot,\ve_j)=\sum_{j\ne k}q_{jk}\bigl(\rho(\cdot,\ve_j)-\rho(\cdot,\ve_k)\bigr)+v_k\rho(\cdot,\ve_k),
\end{equation}
where $v_k(\vy):=\sum_{j\ne k}(q_{jk}(\vy)-q_{kj}(\vy))$ is the net inflow rate into regime $k$. The first sum in \eqref{eq:chainsplit} is the generator of a chain that jumps from $\ve_k$ to $\ve_j$ at the transposed rate $q_{jk}(\vy)$. The dual hybrid process $(\vYt,\valphat)$ is defined by
\begin{equation}\label{eq:dualsde}
\dd\vYt_t=\vb(\vYt_t,\valphat_t)\dd t+\vg(\vYt_t,\valphat_t)\dd\vWt_t,
\end{equation}
where $\valphat$ jumps from $\ve_k$ to $\ve_j$ at the rate $q_{jk}(\vYt_t)$. Its generator is $\cAt$, and the potential is $U(\vy,\ve_k):=c(\vy,\ve_k)+v_k(\vy)$. Then \eqref{eq:pred} reads $\partial_t\rho_t=\cAt\rho_t+U\rho_t$.

\begin{proposition}[Dual representation]\label{prop:dual}
Let $\vf(\cdot,\ve_k)\in C^{2}(\cD)$ and $\mSig(\cdot,\ve_k)\in C^{3}(\cD)$ with $\mSig$ positive semidefinite, let the $q_{jk}$ be bounded and continuous, and let \eqref{eq:pred} have on $[s,s+h]$ a classical solution that is $C^{2}$ in $\vy$. Let $\cD'$ be a bounded open set whose closure lies in $\cD$, and let $\zeta$ be the exit time of $\vYt$ from $\cD'$. Then for $(\vy,\ve_k)\in\cD'\times\cE$
\begin{multline}\label{eq:fk}
\rho_{s+h}(\vy,\ve_k)=\E_{\vy,\ve_k}\Bigl[e^{\int_0^{h\wedge\zeta}U(\vYt_r,\valphat_r)\dd r}\\
\times\rho_{s+h-h\wedge\zeta}\bigl(\vYt_{h\wedge\zeta},\valphat_{h\wedge\zeta}\bigr)\Bigr],
\end{multline}
where $\E_{\vy,\ve_k}$ conditions on $(\vYt_0,\valphat_0)=(\vy,\ve_k)$. On the event $\{\zeta>h\}$ the integrand equals $e^{\int_0^{h}U}\rho_s(\vYt_h,\valphat_h)$.
\end{proposition}
\begin{proof}
Let $\psi(r,\cdot):=\rho_{s+h-r}$ and $M_r:=e^{\int_0^{r}U}\psi(r,\vYt_r,\valphat_r)$. It\^o's formula for the hybrid process gives $\dd M_r=e^{\int_0^{r}U}[(\partial_r\psi+\cAt\psi+U\psi)\dd r+\dd N_r]$, where $N$ is a local martingale, and the bracket vanishes by \eqref{eq:dualcoef}--\eqref{eq:chainsplit}. On $[0,h\wedge\zeta]$ the path stays in the bounded set $\cD'$, where $\psi$, $\nabla\psi$, $\vg$ and $U$ are bounded, so the integrand of the stochastic integral in $N$ is bounded and the stopped process $M_{\cdot\wedge\zeta}$ is a martingale. Hence $\rho_{s+h}(\vy,\ve_k)=M_0=\E[M_{h\wedge\zeta}]$, which is \eqref{eq:fk}.
\end{proof}

The dual process has the negated drift of the diffusion, corrected by the divergence of $\mSig$, and a chain with the transposed intensities. The potential is the compressibility of the drift plus the net inflow of the chain. Ellipticity is not required, and the regularity of $\rho$ is an assumption. In the model of Section~\ref{sec:power} the noise acts on the dissipative blocks and not on the generator angles, so \eqref{eq:pred} is a kinetic Fokker--Planck equation \cite{wang2013, halder2022}. It is hypoelliptic because the frequencies drive the angles. With constant intensities, as in that model, the coupling in \eqref{eq:pred} is a zeroth-order term with smooth coefficients. The solution is then smooth by H\"ormander's theorem applied regime by regime with the coupling as a source term, and the multiplication by the Gaussian likelihood \eqref{eq:obs_inst} preserves smoothness, so the regularity hypothesis holds on every observation interval. The drift of that model is smooth on $\cD=\{\bm{V}_\ell>0\}$, but its derivatives are unbounded as a load voltage tends to zero or to infinity. This is why Proposition~\ref{prop:dual} is stated on a bounded $\cD'$. The scheme of Section~\ref{sec:regress} applies the representation with $\cD'$ the region in which the load voltages exceed a floor, and it discards the paths that exit. The discarded term is the mass that enters $\cD'$ from outside during the inner step; at the noise level of the model this mass is negligible, and the exits are counted. Since the diffusion coefficient of the model is constant, $\vb=-\vf$ is the time reversal of the dynamics of topology $k$. The potential $c=\tr(\bm{S}\nabla^{2}\cH^{(k)})$ is the trace of the dissipation, the sum of the generator damping rates and of the state-dependent relaxation rates of the load blocks. The reversed dynamics are anti-damped. Two rates govern their use over an inner step. The trace $c$ sets the growth $e^{ch}$ of the weight in \eqref{eq:fk}. The largest eigenvalue $\Lambda_{\max}$ of $\bm{S}\nabla^{2}\cH^{(k)}$ sets the separation $e^{\Lambda_{\max}h}$ of neighbouring dual paths and must be resolved by the substep $h/K$ of Section~\ref{sec:regress}. The inner step is therefore restricted to $\Lambda_{\max}h\lesssim1$, and the inner grid is a stability constraint as well as a splitting. State-dependent intensities enter the dual chain and $v_k$ pointwise, and no closure is needed.

\subsection{Representation and One-Step Regression}\label{sec:regress}

In $d$ dimensions the density is represented on the logarithmic scale, as in \cite{baagmark2023}, and relative to a proposal. Regime $k$ at $s_\nu$ is represented by
\begin{equation}\label{eq:repr}
\Phi^{(\nu)}_k(\vy)=\log\varphi^{(\nu)}_k(\vy)+\cQ_k(\vu)+\cN_k(\vu),
\end{equation}
where $\varphi^{(\nu)}_k$ is the proposal density of Section~\ref{sec:normal}, $\vu=\bm{L}_k^{-1}(\vy-\bm{\mu}_k)$ is the input whitened by the mean and the Cholesky factor of the covariance of the regime's cloud, $\cQ_k$ is a quadratic form whose Hessian is constrained to be negative semidefinite, and $\cN_k$ is a multilayer perceptron with three hidden layers of width $128$ and the SiLU activation. The network represents the log-ratio $\log(\rho/\varphi_k)$: the proposal provides the location and scale, $\cQ_k$ the Gaussian part of the correction in closed form, and $\cN_k$ the remainder. Two provisions make the representation well defined away from the regression points, where the targets of the next step evaluate it. The log-ratio is capped at the largest fitted value plus one. Outside the balls, in the whitened coordinates of either proposal component, that enclose the regression points, the perceptron $\cN_k$ is faded out linearly over a margin of half a whitened unit, and only $\log\varphi_k+\cQ_k$ remains. Since the Hessian of $\cQ_k$ is negative semidefinite, the represented density is bounded by a constant times the proposal, is integrable, has Gaussian-like tails, and does not extrapolate the perceptron beyond its data. The region where the fade-out acts contains little mass. For a ball of radius $\varrho$ in whitened coordinates with $\varrho^{2}\ge d$, the proposal mass outside it is $\PP(\chi^{2}_d\ge\varrho^{2})\le\exp\bigl(-(\sqrt{2\varrho^{2}-d}-\sqrt d)^{2}/4\bigr)$ \cite{laurent2000}, and since $\varrho$ is the distance of the farthest regression point and the points are proposal samples, this mass is of the order of $n/J$.

Given $\Phi^{(\nu)}$, the target at $(\vy,\ve_k)$ is the logarithm of \eqref{eq:fk},
\begin{equation}\label{eq:target}
T^{(\nu)}(\vy,\ve_k)=\log\E_{\vy,\ve_k}\Bigl[e^{\int_0^{h}U(\vYt_r,\valphat_r)\dd r+\Phi^{(\nu)}_{\valphat_h}(\vYt_h)}\Bigr],
\end{equation}
estimated by $L$ dual paths from each regression point. The diffusion is discretized by the Heun scheme with $K$ substeps. The scheme has weak order two for additive noise and a smooth terminal function \cite{kloeden1992}. The terminal function here is smooth, and the paths that leave $\cD'$ are discarded, as in the stopped form of Proposition~\ref{prop:dual}. The chain is discretized by at most one jump per inner step. Paths with two or more jumps have probability of order $(\bar qh)^{2}$, where $\bar q$ bounds the out-rates. Relative to the mass of a regime that is entered at a rate $\lambda$, their contribution is of order $\bar qh$. In the model of Section~\ref{sec:power} no regime other than the intact one has an inflow, so the dual chain makes at most one jump and the truncation is exact.

The jump is not simulated but importance sampled, because of the inflow sheet of Section~\ref{sec:power}. The target at a point of the sheet is dominated by the paths whose jump time $r$ brings the dual path back onto the mode. Those jump times form a window of width $w/|\bm{a}_k-\bm{a}_1|$ in $(0,h)$, of the order of a millisecond, and simulated jumps at the rate $\bar q$ would almost never fall into it. Write $\bar q_k(\vy):=\sum_{j\ne k}q_{kj}(\vy)$ for the out-rate of regime $k$. The survival factors of the dual chain and the chain part of $U$ combine into $e^{-\int\bar q}$. Let $\cJ_k$ be the set of regimes $j$ with $\sup_{\cD}q_{jk}>0$. If $\cJ_k$ is empty, as for the intact regime of Section~\ref{sec:power}, no path jumps, and each path has the exponent $A=\int_0^{h}(c-\bar q_k)\dd r+\Phi^{(\nu)}_k(\vYt_h)$. Otherwise half of the $L$ paths are forced to jump, at a time $r$ stratified over $(0,h)$ and to a destination $j\in\cJ_k$ drawn with probability $p_j\propto(q_{jk}(\vy)+\gamma\bar q)\max(\widehat\pi_j,\gamma)$. The floor $\gamma>0$ keeps every destination that the chain can reach at the jump point in the support of the proposal. These paths have the exponent
\begin{multline}\label{eq:jumpw}
A=\int_0^{h}c\dd r'-\int_0^{r}\bar q_k\dd r'-\int_r^{h}\bar q_j\dd r'\\
+\log\frac{2h\,q_{jk}(\vYt_r)}{p_j}+\Phi^{(\nu)}_j(\vYt_h),
\end{multline}
and the other half do not jump and have $A=\int_0^{h}(c-\bar q_k)\dd r+\log2+\Phi^{(\nu)}_k(\vYt_h)$. The integrals in \eqref{eq:jumpw} run along the path by the trapezoidal rule, $p_j/(2h)$ is the forced density of $(r,j)$, and the substep that contains $r$ is split at $r$. The stratification turns the Poisson count of hits of the window into a quadrature in $r$ with nodes at spacing $2h/L$. The spacing must not exceed the width of the window. At low observation rates this condition fixes $L$ in proportion to $\Delta$, or $M>1$. With $A^{(\iota,p)}$ the exponent of path $p$ from the point $(\vy^{\iota},\ve_{k^{\iota}})$, the estimate is $\widehat T^{\iota}=\log\frac1L\sum_{p}e^{A^{(\iota,p)}}$. The estimates of a regime are clipped from below at their maximum minus $30$, since values further down contribute no mass. The clipping replaces a possible $-\infty$ by a finite target and does not affect the masses. The regression of $\Phi^{(\nu+1)}$ on the targets is done per regime. $\cN_k$ is warm started from $\theta^{(\nu)}$, evaluated in the whitened coordinates of the new proposal. $\cQ_k$ is fitted by ridge least squares in closed form to the targets minus the warm-started $\cN_k$, with the Hessian projected onto the negative semidefinite cone, and the residual of the projection is left to $\cN_k$. $\cN_k$ is then trained on the remaining residual by Adam with learning rate $10^{-3}$ and stopped early on a held-out fifth of the regression points, checked every ten epochs with a patience of three checks, so that the correction does not fit the Monte Carlo noise of the targets. The loss is
\begin{equation}\label{eq:loss}
\cL^{(\nu)}_k=\frac{n}{J}\sum_{\iota:k^{\iota}=k}\bigl(\cQ_k(\vu^{\iota})+\cN_k(\vu^{\iota})+\log\varphi^{(\nu+1)}_k(\vy^{\iota})-\widehat T^{\iota}\bigr)^{2}\!,
\end{equation}
with $J/n$ regression points per regime drawn from $\varphi^{(\nu+1)}_k$. The log-mean-exp estimate has a Jensen bias of order $\mathrm{cv}^{2}/(2L)$, where $\mathrm{cv}$ is the coefficient of variation of $e^{A}$, and $L$ controls it. No derivative of $\Phi$ appears. The operator is applied through the paths, and the network is evaluated only at their endpoints.

\subsection{Clouds, Proposal, Masses, and the Observation Step}\label{sec:normal}

The proposal is built from $n$ stratified clouds of $N_c$ particles, one per regime, which follow the shape of the regime densities. Over an inner step the cloud of regime $k$ becomes a weighted resample of two sets of particles. The first set consists of its own particles advanced under the dynamics of $k$, with weight $\widehat\pi_ke^{-\bar q_kh}$. The second set consists of the particles of every other cloud $j$ that jump into $k$ at a time uniform on $(0,h)$, advanced under $j$ before the jump and under $k$ after it, with weight $\widehat\pi_jq_{jk}h$ evaluated at the jump point. The cloud of a regime of small mass is thereby the inflow sheet itself. The proposal of regime $k$ is the equal mixture of the Gaussian with the mean and covariance of its cloud and of the overall Gaussian with the moments of all clouds weighted by $\widehat\pi$. Both covariances are inflated by the factor $\kappa^{2}$ with $\kappa=1+d^{-1/2}$, that is, by $\kappa$ on the standard deviations. The first component follows the sheet, and the second covers the mode where every sheet originates. The inflation is tied to $d$ for the following reason. Importance sampling of a standard Gaussian in $d$ dimensions from the Gaussian inflated by $\kappa$ has weights whose second moment is $(\kappa^{2}/(2-\kappa^{-2}))^{d/2}$. For a fixed $\kappa>1$ this grows geometrically in $d$, whereas for $\kappa=1+d^{-1/2}$ it stays below $e^{2}$ for every $d$. The covariances have a floor of five percent of the measurement noise variance, so that a collapsed cloud cannot make the proposal degenerate. The masses $m_k$ are $d$-dimensional integrals, evaluated by importance sampling from the proposal,
\begin{equation}\label{eq:is}
\widehat m_k=\frac1{J'}\sum_{\iota=1}^{J'}\exp\bigl(\Phi_k(\bm{\xi}^{\iota})-\log\varphi_k(\bm{\xi}^{\iota})\bigr),
\end{equation}
with $\bm{\xi}^{\iota}\sim\varphi_k$ independent, together with the regime means, the effective sample size of the weights and the standard error of the estimate. Between observations the clouds are propagated particles, independent of the regression. The cloud determines where the network is fitted and where the integrals are sampled, and no estimate is read from its particles.

At $s_M=t_i$ the update \eqref{eq:update} is a composition on the log scale,
\begin{equation}\label{eq:compose}
\Phi^{\mathrm{post}}_k(\vy)=\Phi^{(M)}_k(\vy)+\log\ell_k(\vobs_i\mid\vy)-\log\widehat Z_i,
\end{equation}
which is not refitted: $\Phi^{\mathrm{post}}$ is the terminal function in the targets \eqref{eq:target} of the first inner step of the next interval, whose regression absorbs it. The update is therefore exact up to the normalization. The posterior masses are sampled from the exact Bayesian update of the mixture proposal under the linear Gaussian likelihood \eqref{eq:obs_inst}. Every component is Kalman updated and reweighted by its marginal likelihood, which gives $\varphi^{\mathrm{post}}$, and $\widehat m^{\mathrm{post}}_k$ is \eqref{eq:is} with $\Phi^{(M)}_k+\log\ell_k$ in place of $\Phi_k$ and $\varphi^{\mathrm{post}}_k$ in place of $\varphi_k$. Then $\widehat Z_i=\sum_k\widehat m_k^{\mathrm{post}}/\sum_k\widehat m_k^{\mathrm{pre}}$, where $\widehat m^{\mathrm{pre}}$ are the masses at the end of the last inner step. The clouds are redrawn from the weighted posterior samples of every regime whose effective sample size is at least $N_{\mathrm{ess}}$, eight in the implementation, so that after each observation the clouds follow the represented posterior rather than their own particle approximation of it. A regime below the threshold draws its cloud from $\varphi^{\mathrm{post}}_k$ itself, which has the width of the observation update. If the effective sample size of every regime is below the threshold, which happens when an observation falls outside the represented support, the representation is reset to $\varphi^{\mathrm{post}}$ and the event is recorded. Subtracting $\log\widehat Z_i$ in \eqref{eq:compose} keeps the representation at a bounded level, and the shift accumulates in $\sum_i\log\widehat Z_i$.

\subsection{Algorithm}\label{sec:algo}

Algorithm~\ref{alg:ds} lists one observation interval. Its cost is dominated by the $J\times L$ dual paths of each inner step, each a $d$-dimensional Heun recursion over $K$ substeps, and by the evaluation of $\Phi^{(\nu)}$ at their endpoints. The paths are independent, so a step is a tensor of size $J\times L\times d$ advanced $K$ times, and the only backward pass is the regression \eqref{eq:loss} on $J$ points. For $J=2^{12}$, $L=2^{8}$, $d=17$ and $K=8$ the path tensor occupies about $71$~MB in single precision, so a consumer-grade graphics processor runs a step. The number of coefficients of $\cQ_k$ is $(d+1)(d+2)/2$, which is $1830$ for $d=59$. With ten regression points per coefficient and $n=7$ regimes, $J\approx1.3\times10^{5}$, and the path tensor at $L=2^{8}$ reaches $8$~GB, which is processed in batches of points. $J$, $L$ and $d$ are the axes along which the computation scales.

\begin{algorithm}[t]
\caption{One observation interval of the switching deep splitting filter}
\label{alg:ds}
\begin{algorithmic}[1]
\REQUIRE $\Phi^{\mathrm{post}}$, clouds and $\widehat\pi$ at $t_{i-1}$; observation $\vobs_i$; $M$, $K$, $L$, $J$, $J'$, $N_{\mathrm{ess}}$.
\STATE $\Phi^{(0)}\leftarrow\Phi^{\mathrm{post}}$.
\FOR{$\nu=0,\dots,M-1$}
\STATE advance the clouds one inner step with the chain; build $\varphi^{(\nu+1)}$.
\STATE draw $J/n$ points $\vy^{\iota}\sim\varphi^{(\nu+1)}_k$ per regime $k$.
\STATE simulate $L$ dual paths \eqref{eq:dualsde} from each point over $[0,h]$ (Heun, $K$ substeps; half with a stratified forced jump); accumulate $A^{(\iota,p)}$ by \eqref{eq:jumpw}.
\STATE $\widehat T^{\iota}\leftarrow\lme_pA^{(\iota,p)}$; fit $\Phi^{(\nu+1)}$ by \eqref{eq:loss} from $\theta^{(\nu)}$.
\STATE $\widehat m_k$, means, ESS by \eqref{eq:is}; record the mass drift \eqref{eq:drift} and the regime balance; $\widehat\pi\leftarrow\widehat m/\sum_j\widehat m_j$.
\ENDFOR
\STATE $\widehat m^{\mathrm{pre}}\leftarrow\widehat m$; Kalman update of every component of $\varphi^{(M)}$ gives $\varphi^{\mathrm{post}}$; $\widehat m^{\mathrm{post}}_k$ by \eqref{eq:is} from $\varphi^{\mathrm{post}}_k$ with $\Phi^{(M)}_k+\log\ell_k$; $\widehat Z_i\leftarrow\sum_k\widehat m^{\mathrm{post}}_k/\sum_k\widehat m^{\mathrm{pre}}_k$; $\Phi^{\mathrm{post}}$ by \eqref{eq:compose}; redraw the clouds of the regimes with ESS $\ge N_{\mathrm{ess}}$, or reset if none.
\RETURN $\Phi^{\mathrm{post}}$, $\widehat\pi_k=\widehat m_k^{\mathrm{post}}/\sum_j\widehat m_j^{\mathrm{post}}$, the posterior mean, $\log\widehat Z_i$.
\end{algorithmic}
\end{algorithm}

\subsection{Error Accumulation and Diagnostics}\label{sec:theory}

Write $\cP_h$ for the one-step prediction map \eqref{eq:fk} on $\cD'$, $\ell\rho$ for the update \eqref{eq:update}, and $\|\log\widehat\rho-\log\rho\|_\infty$ for the supremum over $\cD'\times\cE$ of the log-ratio of two positive functions.

\begin{proposition}[Non-expansiveness]\label{prop:stab}
Under the conditions of Proposition~\ref{prop:dual}, if $\|\log\widehat\rho-\log\rho\|_\infty\le\eta$, then $\|\log\cP_h\widehat\rho-\log\cP_h\rho\|_\infty\le\eta$ and $\|\log(\ell\widehat\rho)-\log(\ell\rho)\|_\infty=\eta$. Hence, with $\eta_\nu^{(i)}$ the sup-norm error of the $\nu$-th inner step of interval $i$, the error of the represented density at $t_N$ is at most the initial error plus $\eta_N:=\sum_{i,\nu}\eta_\nu^{(i)}$. Every unnormalized regime mass then has relative error at most $e^{\eta_N}-1$, and every regime probability and every $Z_i$, which are ratios of such masses, at most $e^{2\eta_N}-1$.
\end{proposition}
\begin{proof}
$\cP_h$ is linear and positive, so $e^{-\eta}\rho\le\widehat\rho\le e^{\eta}\rho$ implies $e^{-\eta}\cP_h\rho\le\cP_h\widehat\rho\le e^{\eta}\cP_h\rho$. The update multiplies both sides by the same $\ell_k$, and normalization shifts both logarithms by one constant. The accumulation is the triangle inequality, the mass bound is the integral of the pointwise bound, and the ratio bound follows from dividing two quantities that are each within the factor $e^{\pm\eta_N}$ of their true values.
\end{proof}

Proposition~\ref{prop:stab} states that no constant of the form $e^{\bar Uh}$ or $\|\ell\|_\infty$ appears on the logarithmic scale. Such constants would appear in a sup-norm bound on the densities themselves, and $\|\ell\|_\infty=(2\pi)^{-(2n_g+1)/2}\det(\bm{R})^{-1/2}$ for the phasor likelihood. The composition \eqref{eq:compose} is exact, and the accumulation over $NM$ steps is additive. The normalized filter is in addition contractive when the prediction mixes \cite[Ch.~10]{bain2009}, which the bound does not exploit. The bound holds on $\cD'$. Outside $\cD'$ the represented density is not evaluated, and the true mass there enters the masses and $Z_i$ additively. The importance sampling error of \eqref{eq:is} is a further term, with the standard error of the estimate. The one-step error has four parts. The weak error of the Heun scheme for the dual diffusion is of order $(h/K)^{2}$ \cite{kloeden1992}. The truncation of the dual chain to one jump is of the order given in Section~\ref{sec:regress}, and zero for the model of Section~\ref{sec:power}. The Monte Carlo error and the Jensen bias of the log-mean-exp target both decrease in $L$, with the jump time resolved to $2h/L$ by the stratification. The regression error is measured in $L^{2}(\varphi^{(\nu)})$ and controls the sup norm only on sets that the proposal dominates, which is why the proposal is inflated and the perceptron is faded out beyond the regression data. For the non-switching equation the error analysis of the deep splitting step is in \cite{beck2021, neufeld2024}, and the convergence of the prediction--update recursion under a H\"ormander condition is in \cite{baagmark2026}. The chain adds a bounded potential and a jump of bounded intensity, and the same analysis applies with constants that depend on $\bar q$.

Integrating \eqref{eq:pred} over $\cD$ and summing over $k$ gives $\frac{\dd}{\dd t}\sum_km_k(t)=0$ between observations, since the divergence terms integrate to zero and the chain terms cancel. The relative drift of the represented total mass across an inner step,
\begin{equation}\label{eq:drift}
\Bigl|\sum_k\widehat m_k(s_{\nu+1})\Big/\sum_k\widehat m_k(s_\nu)-1\Bigr|,
\end{equation}
is computed from \eqref{eq:is} and is a one-step error indicator that requires no reference solution. The effective sample size of the weights in \eqref{eq:is} is a second indicator. It reports whether the proposal still covers the represented density. The total drift is necessary and not sufficient: a density with the right mass and the wrong shape passes it, and a regime whose mass is $10^{-6}$ of the total is invisible in it. The masses of the single regimes obey $\frac{\dd}{\dd t}m_k=\sum_j\int_{\cD}q_{jk}(\vy)\rho_t(\vy,\ve_j)\dd\vy$, which for constant intensities is the closed linear system $\frac{\dd}{\dd t}\bm{m}=\bm{Q}^{\mathsf T}\bm{m}$ with $\bm{Q}=(q_{jk})$. In that case the deviation of $\widehat m_k(s_{\nu+1})$ from $(e^{h\bm{Q}^{\mathsf T}}\widehat{\bm{m}}(s_\nu))_k$, measured against the standard error of \eqref{eq:is}, is a per-regime indicator that is sensitive to the rare regimes. In the linearized constant-intensity limit of the model the first two moments of $\rho_t$ propagate by the exact moment system of \cite[Prop.~1]{kikuchi2026}, and the deviation of the importance-sampled moments from that system is a shape-sensitive check that this limit makes available.

\section{Discussion}\label{sec:discussion}

Five limitations follow from the construction. First, the mass drift is a necessary indicator only, and the effective sample size reports the coverage by the proposal. A density with the right masses, a covered support and the wrong shape passes both, which is why the linearized constant-intensity limit, with its exact moments, serves as the shape-sensitive check. Second, the representation is reliable only on the support of the regression points, so a regime whose density develops mass where no cloud particle is cannot recover it within an inner step. The inflow construction of the clouds keeps the sheets covered, and a model with jumps of the factor itself would need the clouds to jump too. Third, the cost per inner step grows linearly in $d$ through the path tensor and quadratically through $\cQ_k$, whose coefficients are fitted in closed form from $J/n$ points per regime. The regression budget must grow at that rate, and beyond $d$ of a few tens the quadratic part would be restricted to a diagonal or low-rank form. Fourth, the Gaussian components of the proposal are the simplest choice that follows a sheet. A curved sheet over a long prediction step is covered only through the inflation, and a mixture of several Gaussians per regime is the natural refinement. Fifth, the variance of the target \eqref{eq:target} grows when the density at the start of the step is much narrower than the transition kernel of the dual diffusion over the step, since few paths then reach the region where the terminal function is large. This is the case when the process noise over an inner step exceeds the width of the posterior, and $L$ or a shorter inner step controls it.

Three extensions follow as well. The composition \eqref{eq:compose} makes $\sum_i\log\widehat Z_i$ available from quantities that are computed anyway, so the scheme is a likelihood evaluator. With the model parameters appended to the network input and the dual paths simulated under them, one regression per inner step serves a neighbourhood of parameter values, and the inverse problem of \cite{nagel2022, kikuchi2026} is posed on the density level. Per-line outage states form a product chain with $2^{\beta}$ regimes for $\beta$ lines. They enter the dual process through the transposed intensities alone and the scheme through one head per regime. The regression cost is linear in the number of regimes represented, which is exponential in $\beta$ for the full product chain, so the construction is practical only when the regimes are restricted to those reachable within a window, as in the first-failure chain of Section~\ref{sec:power} or with at most two failures. The dual chain cost per path is one jump per inner step whatever the number of regimes. A differential-algebraic variant of the power system, with the load voltages as algebraic variables, changes only the drift evaluation in the dual paths.

A systematic numerical evaluation of the scheme is in progress and will be reported in a subsequent version. It uses the IEEE 30-bus system of \cite{roth2021} ($d=59$) with the network data of that paper, and the WSCC 9-bus system ($d=17$) as the small case. The load relaxation parameters $\bm{D}_d$ and $\varepsilon$ are larger than the values of \cite{roth2021}, so that $\Lambda_{\max}h\lesssim1$ holds at the phasor rate, and they are stated with the results. The thresholds $\Theta_l^{\max}$ are set at a fixed margin above the equilibrium line energies rather than at the ratings, and $\tau$ is chosen so that the process noise over one observation interval is of the order of the phasor noise, which keeps the barriers at a few $\tau$ and the rates in the range of $10^{-4}$ to $10^{-2}$ per second. Both are parameters of the test bench and are stated with the results. The cases use the sine drift and its linearization, under full and partial phasor deployment, at rates between $2$ and $30\,\mathrm{Hz}$, in windows of $10$ seconds that contain the failure of one monitored line at a prescribed time, as in the protocol of \cite{yang2021}, or no failure, for the false-alarm rate. Under a partial deployment the mode of the intact regime is wide in the unobserved coordinates, and the sheet is thin only in the observed ones, while its mass is unchanged. Because the chain of the model makes at most one jump per window, the posterior of an outage regime is an integral over the failure time of non-switching filtering problems, each started from the intact posterior at the failure time under the outage topology. The reference posterior is computed from this decomposition on a grid of failure times, with a particle filter for each term. It does not degenerate when $\lambda h$ is small, whereas a bootstrap particle filter of the switching model with $2^{20}$ particles does. The comparison is against that reference, the bootstrap particle filter, the interacting multiple model filter with one extended or unscented Kalman filter per regime \cite{blom1988}, and, in the linearized limit, the exact-moment recursion of \cite{kim1994, kikuchi2026}. The quantities compared are the errors of the posterior mean, the identification of the failed line, the detection delay and the receiver operating characteristic of the regime probability over the detection threshold, the accumulated $\sum_i\log\widehat Z_i$, the wall time per observation, and the diagnostics of Section~\ref{sec:theory}. The intensities of the model are constant. A cell with the loading-dependent intensities of \cite{chen2005}, which the scheme accommodates without change, is a possible extension.

\section{Conclusion}\label{sec:conclusion}

I have written the filtering equations of a regime-switching diffusion with state-dependent intensities as one Feynman--Kac expectation over a dual hybrid process and solved them by deep splitting. The scheme has one log-density head per regime relative to a Gaussian proposal built from stratified particle clouds, a stratified jump-time importance sampling of the dual chain that resolves the inflow sheets of the low-mass regimes, an observation step without training, and importance-sampled regime masses. The relative error of the represented density is non-expansive under both phases, so that the global error is the sum of the one-step errors, and the drift of the conserved mass is an error indicator that requires no reference solution. The scheme was specified for the dynamic state estimation of a power system under hidden line outages, with the stochastic structure-preserving swing dynamics and the kinetic Monte Carlo failure rates of \cite{roth2021} taken as they stand. That model is outside the affine class, and its outage regimes are rare. The inflow sheet of a regime that has not yet occurred is the feature that a density-level scheme has to resolve. A moment closure cannot represent it, and a particle representation loses it at the rates of a securely operated grid.


\begin{thebibliography}{99}
\setlength{\itemsep}{0pt}

\bibitem{yin2010} G. G. Yin and C. Zhu, \emph{Hybrid Switching Diffusions: Properties and Applications}. New York, NY, USA: Springer, 2010.

\bibitem{costa2013} O. L. V. Costa, M. D. Fragoso, and M. G. Todorov, \emph{Continuous-Time Markov Jump Linear Systems}. Berlin, Germany: Springer, 2013.

\bibitem{bauerle2015} N. B\"auerle, I. Gilitschenski, and U. D. Hanebeck, ``Exact and approximate hidden Markov chain filters based on discrete observations,'' \emph{Stat. Risk Model.}, vol. 32, no. 3--4, pp. 159--176, 2015.

\bibitem{blom1988} H. A. P. Blom and Y. Bar-Shalom, ``The interacting multiple model algorithm for systems with Markovian switching coefficients,'' \emph{IEEE Trans. Autom. Control}, vol. 33, no. 8, pp. 780--783, 1988.

\bibitem{kim1994} C.-J. Kim, ``Dynamic linear models with Markov-switching,'' \emph{J. Econom.}, vol. 60, no. 1--2, pp. 1--22, 1994.

\bibitem{zhao2019} J. Zhao \emph{et al.}, ``Power system dynamic state estimation: Motivations, definitions, methodologies, and future work,'' \emph{IEEE Trans. Power Syst.}, vol. 34, no. 4, pp. 3188--3198, 2019.

\bibitem{kundur1994} P. Kundur, \emph{Power System Stability and Control}. New York, NY, USA: McGraw-Hill, 1994.

\bibitem{milano2013} F. Milano and R. Z\'arate-Mi\~nano, ``A systematic method to model power systems as stochastic differential algebraic equations,'' \emph{IEEE Trans. Power Syst.}, vol. 28, no. 4, pp. 4537--4544, 2013.

\bibitem{roth2021} J. Roth, D. A. Barajas-Solano, P. Stinis, J. Weare, and M. Anitescu, ``A kinetic Monte Carlo approach for simulating cascading transmission line failure,'' \emph{Multiscale Model. Simul.}, vol. 19, no. 1, pp. 208--241, 2021.

\bibitem{tate2008} J. E. Tate and T. J. Overbye, ``Line outage detection using phasor angle measurements,'' \emph{IEEE Trans. Power Syst.}, vol. 23, no. 4, pp. 1644--1652, 2008.

\bibitem{yang2021} X. Yang, N. Chen, and C. Zhai, ``Dynamic power systems line outage detection using particle filter and partially observed states,'' arXiv:2107.06754, 2021.

\bibitem{beck2021} C. Beck, S. Becker, P. Cheridito, A. Jentzen, and A. Neufeld, ``Deep splitting method for parabolic PDEs,'' \emph{SIAM J. Sci. Comput.}, vol. 43, no. 5, pp. A3135--A3154, 2021.

\bibitem{beck2020} C. Beck, S. Becker, P. Cheridito, A. Jentzen, and A. Neufeld, ``Deep learning based numerical approximation algorithms for stochastic partial differential equations and high-dimensional nonlinear filtering problems,'' arXiv:2012.01194, 2020.

\bibitem{baagmark2023} K. B{\aa}gmark, A. Andersson, and S. Larsson, ``An energy-based deep splitting method for the nonlinear filtering problem,'' \emph{Partial Differ. Equ. Appl.}, vol. 4, no. 2, Art. no. 14, 2023.

\bibitem{crisan2022} D. Crisan, A. Lobbe, and S. Ortiz-Latorre, ``An application of the splitting-up method for the computation of a neural network representation for the solution for the filtering equations,'' \emph{Stoch. Partial Differ. Equ. Anal. Comput.}, vol. 10, no. 3, pp. 1050--1081, 2022.

\bibitem{baagmark2026} K. B{\aa}gmark, A. Andersson, S. Larsson, and F. Rydin, ``A convergent scheme for the Bayesian filtering problem based on the Fokker--Planck equation and deep splitting,'' arXiv:2409.14585, 2026.

\bibitem{baagmark2025} K. B{\aa}gmark and F. Rydin, ``High-dimensional Bayesian filtering through deep density approximation,'' arXiv:2511.07261, 2025.

\bibitem{nagel2022} T. Nagel and M. F. Huber, ``Kalman-Bucy-informed neural network for system identification,'' in \emph{Proc. 61st IEEE Conf. Decision Control (CDC)}, 2022, doi: 10.1109/CDC51059.2022.9993245.

\bibitem{kikuchi2026} T. Kikuchi, ``A Kalman--Bucy informed neural network for identification of regime-switching diffusions, with an application to affine term structure models,'' \emph{Math. Comput. Appl.}, to be published, 2026.

\bibitem{bain2009} A. Bain and D. Crisan, \emph{Fundamentals of Stochastic Filtering}. New York, NY, USA: Springer, 2009.

\bibitem{bergen1981} A. R. Bergen and D. J. Hill, ``A structure preserving model for power system stability analysis,'' \emph{IEEE Trans. Power App. Syst.}, vol. PAS-100, no. 1, pp. 25--35, 1981.

\bibitem{chen2005} J. Chen, J. S. Thorp, and I. Dobson, ``Cascading dynamics and mitigation assessment in power system disturbances via a hidden failure model,'' \emph{Int. J. Electr. Power Energy Syst.}, vol. 27, no. 4, pp. 318--326, 2005.

\bibitem{gyongy2003} I. Gy\"ongy and N. Krylov, ``On the splitting-up method and stochastic partial differential equations,'' \emph{Ann. Probab.}, vol. 31, no. 2, pp. 564--591, 2003.

\bibitem{wang2013} K. Wang and M. L. Crow, ``The Fokker--Planck equation for power system stability probability density function evolution,'' \emph{IEEE Trans. Power Syst.}, vol. 28, no. 3, pp. 2994--3001, 2013.

\bibitem{halder2022} A. Halder, K. F. Caluya, P. Ojaghi, and X. Geng, ``Stochastic uncertainty propagation in power system dynamics using measure-valued proximal recursions,'' \emph{IEEE Trans. Power Syst.}, vol. 38, no. 5, 2023, doi: 10.1109/TPWRS.2022.3217267.

\bibitem{laurent2000} B. Laurent and P. Massart, ``Adaptive estimation of a quadratic functional by model selection,'' \emph{Ann. Statist.}, vol. 28, no. 5, pp. 1302--1338, 2000.

\bibitem{kloeden1992} P. E. Kloeden and E. Platen, \emph{Numerical Solution of Stochastic Differential Equations}. Berlin, Germany: Springer, 1992.

\bibitem{neufeld2024} A. Neufeld, P. Schmocker, and S. Wu, ``Full error analysis of the random deep splitting method for nonlinear parabolic PDEs and PIDEs,'' arXiv:2405.05192, 2024.

\end{thebibliography}
\end{document}